\documentclass[aps,pra,reprint,10pt,superscriptaddress,longbibliography,floatfix]{revtex4-2}
\usepackage{xcolor}
\usepackage[T1]{fontenc}
\usepackage[utf8]{inputenc}
\usepackage{amsmath,amssymb,bm,graphicx,booktabs}
\usepackage{lmodern,microtype}
\usepackage{hyperref}
\hypersetup{colorlinks=true,allcolors=black,pdfauthor={Emanuele Distante, Mustafa Gündoğan}}
\newcommand{\ket}[1]{\lvert #1\rangle}
\newcommand{\bra}[1]{\langle #1\rvert}
\newcommand{\braket}[2]{\langle #1\vert #2\rangle}

\DeclareMathOperator{\Tr}{Tr}
\DeclareMathOperator{\diag}{diag}
\newcommand{\um}{\,\mu\mathrm{m}}
\newcommand{\us}{\,\mu\mathrm{s}}
\newcommand{\ns}{\,\mathrm{ns}}
\newcommand{\MHz}{\,\mathrm{MHz}}
\newcommand{\FCJ}{F_{\mathrm{CJ}}}
\newcommand{\FB}{F_{\mathrm B}}
\newcommand{\qph}{q_{\mathrm{ph}}}
\newcommand{\etaw}{\eta_{\mathrm w}}
\newcommand{\etawr}{\eta_{\mathrm{wr}}}
\newcommand{\CZ}{U_{\mathrm{CZ}}}

\newcommand{\uK}{\,\mu\mathrm K}
\newcommand{\nK}{\,\mathrm{nK}}
\begin{document}
\title{A broadband optical memory interconnect for reconfigurable neutral-atom processors}
\author{Emanuele Distante}
\email{emanuele.distante@unifi.it}
\affiliation{Dipartimento di Fisica e Astronomia, Universit\`a degli Studi di Firenze, Via Sansone 1, 50019 Sesto Fiorentino (Firenze), Italy}
\affiliation{LENS---European Laboratory for Nonlinear Spectroscopy, Universit\`a degli Studi di Firenze, Via Nello Carrara 1, 50019 Sesto Fiorentino (Firenze), Italy}
\author{Mustafa G\"undo\u{g}an}
\email{mustafa.guendogan@physik.hu-berlin.de}
\affiliation{Institut f\"ur Physik and Center for the Science of Materials Berlin, Humboldt-Universit\"at zu Berlin, Newtonstra{\ss}e 15, 12489 Berlin, Germany}
\date{\today}

\begin{abstract}
We propose a free-space optical interconnect for neutral-atom quantum processors in which a Bose--Einstein condensate (BEC) acts as a broadband photonic memory and a mobile communication atom carries entanglement to a local register. Using Autler--Townes splitting, an incident photon is stored as a ground-state spin wave in the BEC. When the communication atom reaches the interaction region, a Rydberg-blockade gate conditionally couples its qubit to the spin-wave occupation. This gate enables heralded entanglement between the communication atoms of distant nodes. At fixed geometry, increasing the BEC density improves the write--read efficiency but can reduce post-gate photon collection. We attribute this reduction to a spatially varying phase imprinted on the spin wave by the Rydberg electron, which persists upon return to the storage manifold. For a 100~MHz input bandwidth, our model predicts that shaped ac Stark pulses compensate this phase and raise the fraction of incident photons collected after the gate from $23.7\%$ to $67.5\%$, close to the $73.3\%$ write--read efficiency of the memory alone.
With one stationary atom beside each BEC, we predict an intrinsic Bell-pair generation rate of $1.3\MHz$ and a conditional fidelity of $99.79\%$ on an elementary quantum repeater link.
\end{abstract}
\maketitle

\section{Introduction}

Arrays of optical tweezers allow individual neutral atoms to be assembled into programmable quantum registers~\cite{endres}. In alkali atoms, quantum information can be stored in long-lived hyperfine states and manipulated with optical or microwave fields. Excitation to Rydberg states provides a controllable interaction between selected atoms and enables two-qubit gates~\cite{jaksch,lukin,saffman}. Together with individual addressing and readout, these capabilities have enabled quantum circuits operating on logical qubits encoded across many physical atoms~\cite{bluvstein2024}.

One route to larger quantum computers is to connect several such registers through optical links. A pair of entangled communication qubits, one at each node, allows the processors to perform joint operations using local gates, measurements and classical communication~\cite{bec_jiang2007,covey2023}. This division of roles between communication and data qubits has been explored with electron and nuclear spins in diamond~\cite{bec_knaut2024,bec_iuliano2026,bec_wei2025} and with $^{88}$Sr$^+$ communication ions and $^{43}$Ca$^+$ memory qubits~\cite{bec_drmota2023,main2025,bec_main2026}. In a tweezer array, the ability to transport entangled atoms coherently~\cite{bluvstein2022} suggests a natural implementation. A communication atom can travel to an optical interface, become entangled with an atom at a remote node, and return to its register for local gates with the data qubits.

Optical cavities provide an established means of coupling a travelling photon to a single atom~\cite{kimble,ritter,reiserer}. Combining a cavity with a tweezer array gives optical access to many individually addressable atoms~\cite{huie2021,wang,desantis}. Recent work has demonstrated control over their positions within the cavity mode~\cite{seubert2025}, multiplexed atom--photon entanglement~\cite{hartung} and cavity-mediated gates~\cite{grinkemeyer}. Cavity interfaces suffer from a bandwidth--efficiency trade-off. A larger cavity linewidth, required for faster operation, lowers the cooperativity at fixed atom--cavity coupling and thus the efficiency. Atomic ensembles offer an alternative route, either inside a cavity~\cite{wade} or in free space, where a photon propagating as a Rydberg polariton interacts with a nearby atom~\cite{Zeytinoglu2026}.

\begin{figure*}[tbp]
\centering
\includegraphics[width=\textwidth]{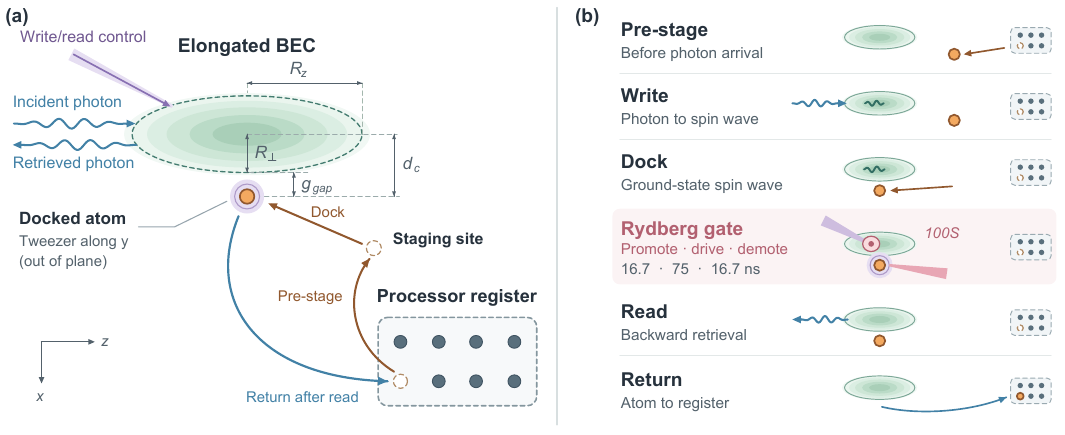}
\caption{A stationary BEC memory coupled to a mobile communication atom. (a) The signal and readout fields propagate along the long axis $z$. The reference docking site is at $x=d_c=R_\perp+g_{\rm gap}$ and $z=0$, where $R_\perp$ and $R_z$ are the transverse and axial Thomas--Fermi radii and $g_{\rm gap}$ is the clearance from the condensate surface. The tweezer propagates along $y$, tangent to the transverse side of the cloud and out of the drawing plane. The condensate tail extends beyond the Thomas--Fermi contour. (b) We stage the atom before the photon arrives and complete the docking move while the excitation is stored as a ground-state spin wave. At the baseline operating point, promotion to $100S_{1/2}$, the target pulse and demotion take $108.3\,\mathrm{ns}$ in total. The atom returns to the processor after readout.}
\label{fig:architecture}
\end{figure*}

In this work, we propose a broadband alternative to cavity coupling in which a stationary Bose--Einstein condensate (BEC) serves as the optical interface to a mobile communication atom, and the two are coupled through Rydberg interactions [Fig.~\ref{fig:architecture}]. The condensate combines a high optical depth, which enables efficient storage and retrieval of broadband photons without a cavity linewidth constraint, with an axial extent that places most of the stored excitation within blockade range of the communication atom. Photon storage in a BEC and entanglement between a BEC and a remote single atom have already been demonstrated~\cite{lettner,riedl}.

We first store the incident photon as a collective ground-state spin wave in the BEC. A single communication atom is then moved to the side of the condensate while the excitation remains in the ground-state manifold~\cite{li}. The memory therefore needs to hold the excitation only during the final docking move and the gate. Once the atom is in position, a controlled-phase gate based on Rydberg blockade between the BEC and the atom entangles the stored excitation with the atomic qubit. During the gate, the spin wave is transiently promoted to a collective Rydberg state and returned to the storage state. Collective emission then directs the excitation into a well-defined optical mode~\cite{dlcz,gorshkov,choi,han,zhao,pu,yu}, and the retrieved photon remains entangled with the communication atom. Two such interfaces can be entangled at a distance by the exchange of a single photon. A beam splitter prepares the photon in a coherent superposition of the two paths, and the photon is stored in one memory or in the other. After the local gates, the retrieved fields interfere on a second beam splitter, and a single detection heralds a Bell pair between the communication atoms.

The optical bandwidth enters only at the write and read steps, while the Rydberg gate acts on the stored spin wave on its own timescale. Both far-detuned Raman storage~\cite{bec_reim2010,bec_reim2011} and resonant Autler--Townes splitting (ATS) storage~\cite{bec_saglamyurek2018,bec_saglamyurek2019,bec_saglamyurek2021} can store short pulses. We use ATS storage, building on the analysis of broadband memories in a BEC by Da Ros and colleagues~\cite{bec_daros2023}. For the subsequent interaction with the communication atom, we draw on ensemble Rydberg repeater proposals~\cite{han,zhao} and Rydberg optical gates~\cite{paredes,tiarks,stolz}.

As in any ensemble memory, the write--read efficiency is set by the optical depth, the spatial and temporal mode matching of signal and control fields, and the ground-state coherence time~\cite{gorshkov}. Here, in addition, the Rydberg gate imprints a spatially varying phase on the stored spin wave. The electron--atom density shift varies across the cloud, so different parts of the spin wave accumulate different phases and interfere less constructively in the collected optical mode. Raising the density therefore improves storage but reduces retrieval after the gate, and a longer target pulse, which improves blockade, gives these phase differences more time to grow. Rydberg excitation in a BEC can also produce molecular resonances and excite the surrounding gas~\cite{heidemann,viteau,balewski,mukherjee,camargo,rammohan,engel,tiwari}. We simulate the full sequence from storage to readout and analyze the density-dependent phase in Sec.~\ref{sec:densityphase}. For a photon bandwidth of 100~MHz, shaped ac Stark pulses compensate this phase and raise the post-gate collection probability from $23.7\%$ to $67.5\%$ at a target pulse duration of $130\ns$, close to the $73.3\%$ write--read efficiency of the memory alone (Sec.~\ref{sec:phasecomp}).

\section{Node architecture and operating sequence}
\subsection{From the optical port to the processor}\label{sec:sequence} We first prepare the communication atom in $\ket{+_a}=(\ket{0_a}+\ket{1_a})/\sqrt2$, where $\ket{0_a}$ and $\ket{1_a}$ are two long-lived atomic states, and transport it from the register to a staging site close to the condensate. Only the final approach of the atom takes place after the photon has been stored.

The photon is stored in the condensate by ATS in a three-level $\Lambda$ scheme, which coherently transfers one atom from the reservoir state $\ket g$ to the storage state $\ket s$, two long-lived atomic states, and creates a collective ground-state spin wave. With $\ket G$ the condensate with all atoms in $\ket g$, the memory qubit is the occupation of a spin-wave mode $h$, $\ket{0_h}=\ket G$ or $\ket{1_h}=\hat S_h^\dagger\ket G$. This single mode suffices for a remote link. A photon split between two nodes is stored as a single excitation shared between their memories (Sec.~\ref{sec:singlelink}), as in ensemble repeater protocols~\cite{dlcz,bec_simon2007}. A photonic qubit can instead be encoded in two orthogonal optical modes, either two spatial modes or two polarizations, as $\alpha\ket{0,1}+\beta\ket{1,0}$. Storage then maps the two optical modes onto two spin-wave modes $h$ and $\nu$, giving $\alpha\ket{0_h1_\nu}+\beta\ket{1_h0_\nu}$. For the transitions in Table~\ref{tab:levels}, a polarization qubit can be converted to two spatial modes, both with $\sigma^-$ polarization and both using $\ket s$.

A Rydberg gate between the communication atom and mode $h$ couples the stored excitation to the atomic qubit. The gate works as follows. After the final docking move, a collective $\pi$ pulse maps $\ket{1_h}$ to $\ket{R_h}$, the state in which the excitation occupies the Rydberg level $\ket R$. A resonant $2\pi$ pulse then drives the atomic transition $\ket{1_a}\leftrightarrow\ket{r_a}$, where $\ket{r_a}$ is a Rydberg state of the communication atom, while $\ket{0_a}$ remains uncoupled. If mode $h$ is empty, the atom in $\ket{1_a}$ completes the rotation and acquires a sign change. If mode $h$ is in $\ket{R_h}$, the Rydberg interaction shifts $\ket{r_a}$ out of resonance, the transition is blocked and the atom returns without a sign change. A second $\pi$ pulse returns $\ket{R_h}$ to $\ket{1_h}$. Up to a local $Z_a$ correction, the sequence implements the controlled-phase gate
\begin{equation}
U_{ha}=\ket{0_h}\bra{0_h}\otimes I_a+\ket{1_h}\bra{1_h}\otimes Z_a,
\label{eq:occupationCZ}
\end{equation}
where $I_a$ is the atomic identity and $Z_a=\ket{0_a}\bra{0_a}-\ket{1_a}\bra{1_a}$. For the two-mode qubit, only mode $h$ is promoted and participates in the gate, while an excitation in mode $\nu$ remains in the ground-state manifold. Promotion gives $(\alpha\ket{0_h1_\nu}+\beta\ket{R_h0_\nu})\ket{+_a}$, the target pulse with the $Z_a$ correction gives $\alpha\ket{0_h1_\nu}\ket{+_a}+\beta\ket{R_h0_\nu}\ket{-_a}$, with $\ket{-_a}=(\ket{0_a}-\ket{1_a})/\sqrt2$, and demotion gives $\alpha\ket{0_h1_\nu}\ket{+_a}+\beta\ket{1_h0_\nu}\ket{-_a}$. Optical retrieval then maps modes $h$ and $\nu$ back onto the two optical modes, leaving the photon entangled with the atom in $\alpha\ket{0,1}\ket{+_a}+\beta\ket{1,0}\ket{-_a}$. Measuring the photon in the logical $X$ basis leaves the atom in $\alpha\ket{+_a}\pm\beta\ket{-_a}$, which a Hadamard gate and, for the $-$ outcome, a $Z_a$ correction turn into $\alpha\ket{0_a}+\beta\ket{1_a}$ (Sec.~\ref{sec:atomphoton}). The communication atom returns to the processor in its hyperfine manifold, where it can interact with data qubits.

For one cycle involving a communication atom, let $T_S^{(0)}$ denote the time required for optical storage, optional phase compensation, readout and synchronization. Let $t_{\rm dock}$ be the final docking time and $t_{\rm promote},t_{\rm demote}$ the durations of the promotion and demotion pulses. The ground-state storage time and duration of the Rydberg sequence are
\begin{align}
T_S&=T_S^{(0)}+t_{\rm dock},\label{eq:TS}\\
T_R&=t_{\rm promote}+2\pi/\Omega_a+t_{\rm demote}.
\label{eq:TR}
\end{align}
For the reference calculation we use a target $2\pi$ pulse on $\ket{1_a}\leftrightarrow\ket{r_a}$ of duration $t_g=75\,\mathrm{ns}$ and Rabi frequency $\Omega_a/2\pi=13.33\,\mathrm{MHz}$. Promotion and demotion each last $16.7\,\mathrm{ns}$, giving $T_R=108.3\,\mathrm{ns}$. The feasibility of these effective drives is discussed in Sec.~\ref{sec:requirements}. After readout, the BEC is available for another storage attempt while the communication atom returns to the register and awaits the herald.

Coherent transport of tweezer atoms, including acceleration, trap transfer and settling, has been demonstrated in neutral-atom processors~\cite{bluvstein2022}. The perturbation of the condensate by the docked atom and its tweezer is analyzed in Sec.~\ref{sec:docking}.

\subsection{Atomic levels and optical couplings}
\label{sec:levels}
We discuss a concrete implementation with $^{87}$Rb atoms. The two ground hyperfine levels serve for storage,
\begin{align}
\ket g&=\ket{5S_{1/2},F=2,m_F=+2},\\
\ket s&=\ket{5S_{1/2},F=1,m_F=0}.
\label{eq:memorylevels}
\end{align}
At low field $\ket g$ lies about $h\times6.835\,\mathrm{GHz}$ above $\ket s$~\cite{bec_steck2025}. The magnetically sensitive spin wave need only remain coherent through the local docking and gate sequence. The communication atom stores the qubit while awaiting the herald.

A bias field along $z$ defines the quantization axis. On the D1 line near $795\,\mathrm{nm}$, the $\sigma^-$ signal and $\sigma^+$ control couple $\ket g$ and $\ket s$, respectively, to $\ket e=\ket{5P_{1/2},F'=1,m_{F'}=+1}$~\cite{bec_steck2025,riedl,bec_saglamyurek2021,bec_daros2023}. Storage absorbs a signal photon and emits into the control field. Thus $\omega_p-\omega_c=\omega_{sg}$ on two-photon resonance, including differential light and magnetic shifts, and $\mathbf K_h=\mathbf k_p-\mathbf k_c$.

The optical calculation includes both $F'=1$ and $F'=2$ D1 manifolds, with the former resonant.

The individually trapped atom can use the clock-state qubit
\begin{align}
\ket{0_a}&=\ket{5S_{1/2},F=1,m_F=0}_a,\\
\ket{1_a}&=\ket{5S_{1/2},F=2,m_F=0}_a.
\label{eq:atomlevels}
\end{align}

The ensemble mapping pulses couple $\ket s$ to $\ket R$ via detuned $5P_{1/2}$ states using $795\,\mathrm{nm}$ ($\sigma^+$) and $474\,\mathrm{nm}$ ($\sigma^-$) light. Neither the ATS control nor the lower mapping field can excite the stretched reservoir on D1, since $\sigma^+$ absorption would require $m_{F'}=+3$. With pure $\sigma^+$ light and all reservoir atoms in $\ket g$, this excludes Raman transfer from $\ket g$ into $\ket s$ by these fields, which could otherwise produce a blockade in an empty memory. The communication atom is driven separately via $5P_{3/2}$ at $780\,\mathrm{nm}$ ($\sigma^+$) and $480\,\mathrm{nm}$ ($\sigma^-$)~\cite{saffman}. We use the $100S_{1/2}$ manifold for both the ensemble state $\ket R$ and the communication-atom state $\ket{r_a}$. We assume selective excitation of the Rydberg components in Table~\ref{tab:levels}. The pair spectrum and optical selectivity must be evaluated for the addressed Rydberg states.

Eliminating the intermediate states at large detuning $\Delta_e$ gives the effective Rabi frequency of the promotion and demotion pulses, which we refer to as mapping pulses,
\begin{equation}
\Omega_m(\mathbf r)=\sum_e
\frac{\Omega_{eR}(\mathbf r)\Omega_{se}(\mathbf r)}{2\Delta_e},
\label{eq:twoPhotonMapping}
\end{equation}
where $\Omega_{se}$ and $\Omega_{eR}$ are the single-photon Rabi frequencies, summed coherently over the intermediate hyperfine and Zeeman states. Because the mapping acts on a single stored excitation, $\Omega_m$ is the single-atom Rabi frequency, without $\sqrt N$ enhancement. Differential ac Stark shifts enter the detuning of these pulses (Sec.~\ref{sec:finitefull}).

For the pair $\ket R\ket{r_a}$ we use an isotropic van der Waals interaction $V=C_6(n)/|\mathbf r-\mathbf r_a|^6$, with $C_6(n)=C_{90}[(n-\delta_S)/(90-\delta_S)]^{11}$ scaled from the ARC value $C_{90}/h=16.5\,\mathrm{THz}\,\mu\mathrm m^6$ at $90S_{1/2}$, with quantum defect $\delta_S=3.131$~\cite{arc2017,arcprimer}. For $100S_{1/2}$ this gives $C_6/h=54.70\,\mathrm{THz}\,\mu\mathrm m^6$. We neglect angular dependence and pair-state mixing and take both Rydberg population lifetimes to be $150\us$.

\begin{table*}[tbp]
\caption{Level assignments for the $^{87}$Rb memory and the individually addressed communication atom. Polarizations are specified for absorption relative to the bias field.}
\label{tab:levels}
\centering\small
\renewcommand{\arraystretch}{1.18}
\begin{tabular}{@{}p{0.21\textwidth}p{0.29\textwidth}p{0.44\textwidth}@{}}
\toprule
State or operation & Atomic assignment & Energy or addressed transition\\\midrule
Memory reservoir $g$ & $5S_{1/2},F=2,m_F=+2$ & All atoms occupy the stretched state $g$ in $\ket G$.\\
Storage level $s$ & $5S_{1/2},F=1,m_F=0$ & $\omega_{sg}=(E_s-E_g)/\hbar\simeq-2\pi\times6.835\,\mathrm{GHz}$ at low field.\\
Optical memory $e$ & $5P_{1/2},F'=1,m_{F'}=+1$ & D1 signal $g\leftrightarrow e$ ($\sigma^-$) and control $s\leftrightarrow e$ ($\sigma^+$).\\
Ensemble Rydberg $R$ & $100S_{1/2}$; $m_J=-1/2$, $m_I=+1/2$ & $s\leftrightarrow R$ through detuned $5P_{1/2}$ with $795\,\mathrm{nm}$ ($\sigma^+$) and $474\,\mathrm{nm}$ ($\sigma^-$) light, at effective Rabi frequency $\Omega_m$.\\
Atomic qubit $0_a,1_a$ & $5S_{1/2},F=1,2$; $m_F=0$ & Hyperfine-separated states; microwave rotations and spatially addressed optical control.\\
Atomic Rydberg $r_a$ & $100S_{1/2}$; $m_J=-1/2$, $m_I=+1/2$ & $1_a\leftrightarrow r_a$ through detuned $5P_{3/2}$ with $780\,\mathrm{nm}$ ($\sigma^+$) and $480\,\mathrm{nm}$ ($\sigma^-$) light, at effective Rabi frequency $\Omega_a$.\\
Interaction & $\ket R\ket{r_a}$ & Pair energy shift $V(\mathbf r-\mathbf r_a)$; the scalar model uses $C_6(100)/|\mathbf r-\mathbf r_a|^6$ (Sec.~\ref{sec:levels}).\\
\bottomrule
\end{tabular}
\end{table*}

\subsection{Experimental requirements}\label{sec:requirements}
The $\pi$ pulses of $16.7\,\mathrm{ns}$ for promotion and demotion correspond to an effective Rabi frequency $\Omega_m/2\pi=30\,\mathrm{MHz}$. From Eq.~\eqref{eq:twoPhotonMapping}, for a single intermediate state, balanced one-photon Rabi frequencies and a detuning $|\Delta_e|/2\pi=5\,\mathrm{GHz}$, this requires one-photon Rabi frequencies of about $2\pi\times548\,\mathrm{MHz}$. The target drive, with $\Omega_a/2\pi=13.33\,\mathrm{MHz}$, requires about $2\pi\times365\,\mathrm{MHz}$. For a dipole matrix element $ea_0$ and a beam waist of $1\um$, a Rabi frequency of $2\pi\times548\,\mathrm{MHz}$ corresponds to a power of $3.8\,\mu\mathrm{W}$. The probability of scattering from the intermediate state is $\pi\Gamma_e/(2|\Delta_e|)$ per $\pi$ pulse, with $\Gamma_e$ its decay rate. Using $\Gamma_e/2\pi=5.746\,\mathrm{MHz}$ on D1 and $6.07\,\mathrm{MHz}$ on D2~\cite{bec_steck2025} gives about $0.18\%$ per mapping pulse and $0.38\%$ for an unblocked $2\pi$ target pulse. This scattering is not included in the collection probabilities and fidelities calculated in the following sections.

The ensemble mapping field can also address $\ket{0_a}$, which has the same internal state as $\ket s$. We assume independent addressing of the condensate and the communication atom. If one beam of the target drive is focused to a waist of $1\um$, its Rabi frequency at $2.5\um$ from the atom is reduced by a factor $\exp[-(2.5)^2]\simeq1.9\times10^{-3}$, and the excitation probability for a resonant spectator with the same coupling during the $2\pi$ pulse is about $3.7\times10^{-5}$. The mapping drive is extended and must instead be shaped or detuned so that it does not address the communication atom. These estimates do not include the actual dipole matrix elements, hyperfine interference and scattering from the reservoir atoms, which must enter an experimental error budget.

\subsection{Optical efficiency and bandwidth}
\label{sec:opticalcomparison}
The bandwidth advantage of the ensemble memory is best seen against the limits of a single-atom cavity interface. Consider a single atom in a cavity with vacuum Rabi coupling $g_c$, field decay rate $\kappa=\kappa_{\rm ex}+\kappa_{\rm loss}$ and polarization decay rate $\gamma_{\rm opt}$. With cooperativity $C=g_c^2/(2\kappa\gamma_{\rm opt})$, the ideal three-level write efficiency obeys~\cite{bec_gorshkov2007cavity,bec_giannelli2018}
\begin{equation}
\eta_{\rm w,cav}\leq\eta_{\rm esc}\frac{2C}{1+2C},
\qquad \eta_{\rm esc}=\frac{\kappa_{\rm ex}}{\kappa}.
\label{eq:cavity_write}
\end{equation}
Here $\kappa_{\rm ex}$ is the coupling rate to the selected port. The bound assumes a matched mode and optimized control, and also applies to readout.

While a high efficiency requires a large cooperativity, a high bandwidth requires a broad cavity linewidth. For a well-coupled cavity at large cooperativity, the bandwidth of the atom--cavity quantum memory scales as~\cite{bec_giannelli2018}
\begin{equation}
B_{\rm cav}\sim
\begin{cases}
g_c^2/\kappa=2C\gamma_{\rm opt},&g_c\ll\kappa,\\[2pt]
\kappa,&g_c\gg\kappa.
\end{cases}
\label{eq:cavity_bandwidth}
\end{equation}
For $g_c\gg\kappa$, narrowing the cavity at fixed $g_c$ therefore raises the efficiency at the cost of bandwidth. At $g_c/2\pi=10\,\mathrm{MHz}$, $\gamma_{\rm opt}/2\pi=3\,\mathrm{MHz}$ and $\eta_{\rm esc}=1$, reducing $\kappa/2\pi$ from $1$ to $0.1\,\mathrm{MHz}$ raises the write bound from $97.1\%$ to $99.7\%$ but reduces the bandwidth tenfold.

For a free-space ensemble the parameter corresponding to the cooperativity is the resonant optical depth $d_{\rm opt}=-\ln\mathcal T$, measured from the weak-probe intensity transmission $\mathcal T$ without a control field. In the ideal one-dimensional $\Lambda$ model, the optimized write efficiency of the ensemble, $\eta_{\rm w,ens}$, approaches unity as $1-\eta_{\rm w,ens}\sim1/d_{\rm opt}$~\cite{gorshkov,bec_gorshkov2007free}.

Unlike in a cavity, bandwidth and efficiency in an ensemble are set by different parameters. The control field sets the bandwidth, whereas the optical depth sets the efficiency. Smooth adiabatic storage requires $T(d_{\rm opt}/2)\gamma_{\rm ens}\gg1$, where $T$ is the pulse duration and $\gamma_{\rm ens}$ the optical coherence decay rate, so the accessible bandwidth grows with optical depth~\cite{bec_gorshkov2007free}. Far-detuned Raman storage accepts broadband pulses~\cite{bec_reim2010,bec_reim2011}, although increasing the detuning at fixed control power weakens the coupling.

Among the broadband protocols, we use nonadiabatic ATS storage, which reaches high efficiency at lower optical depth than far-detuned Raman storage~\cite{bec_saglamyurek2021}. The control field, with Rabi frequency $\Omega_c$ on the $\ket s\leftrightarrow\ket e$ transition, splits the absorption line by roughly the input bandwidth $B$, so $\Omega_c/2\pi\sim B$, and its pulse area and timing determine how much of the optical coherence is transferred to the spin wave~\cite{bec_saglamyurek2018,bec_rastogi2019}. The bandwidth is therefore limited by the available control power and, ultimately, by the $0.81\,\mathrm{GHz}$ separation of the excited hyperfine manifolds on D1~\cite{bec_steck2025}. ATS storage has been demonstrated for single-photon-level pulses in cold $^{87}$Rb~\cite{bec_saglamyurek2019} and for $20\,\mathrm{ns}$ pulses in a BEC~\cite{bec_saglamyurek2021}. We calculate the optical efficiency for the chosen transitions, input mode and control pulses in Sec.~\ref{sec:optical}, and the resulting spin wave sets the excitation distribution $\rho_h(\mathbf r)$ for the gate.

\section{Elongated condensate and optical storage}\label{sec:optical}
\subsection{Trap, optical mode and docking position}
The condensate shape is set by the trap geometry and fixes three competing quantities, namely the optical depth, the density, which sets the Rydberg phase discussed in Sec.~\ref{sec:densityphase}, and the extent of the stored excitation relative to the blockade radius. For a signal propagating along the long axis, the optical depth depends only on the atom number and the transverse radius. An elongated condensate therefore reaches a given optical depth at a lower peak density than a spherical one, which reduces the density-dependent phase, while its length is limited by the requirement that the stored excitation remain within the blockade radius of the communication atom. We consider a condensate confined in a harmonic trap with potential
\begin{equation}
 V_t(b,z)=\frac{m}{2}\left(\omega_\perp^2 b^2+\omega_z^2z^2\right),
 \qquad b=\sqrt{x^2+y^2},
 \label{eq:trap}
\end{equation}
where $m$ is the $^{87}$Rb mass and $\omega_\perp,\omega_z$ are the transverse and axial angular trap frequencies. In the Thomas--Fermi (TF) approximation the condensate density is
\begin{equation}
 n_{\rm TF}(b,z)=n_0\left(1-\frac{b^2}{R_\perp^2}-\frac{z^2}{R_z^2}\right),
 \label{eq:density}
\end{equation}
within the ellipsoid $b^2/R_\perp^2+z^2/R_z^2\le1$ and zero outside, where $n_0$ is its peak density and $R_\perp,R_z$ are its radii. The condensed atom number $N$, the peak density and the trap frequencies satisfy
\begin{align}
 N&=\frac{8\pi}{15}n_0R_\perp^2R_z,\label{eq:number}\\
 g_{\rm aa}n_0&=\frac{m\omega_\perp^2R_\perp^2}{2}
 =\frac{m\omega_z^2R_z^2}{2},\label{eq:trapTF}\\
 g_{\rm aa}&=\frac{4\pi\hbar^2a_s}{m},
\end{align}
with $a_s=98.98a_0$ for the stretched $F=2$ gas~\cite{widera2006spin}.

The selected design has $R_\perp=4\um$ and $R_z=12\um$. The signal propagates along $z$ in a Gaussian mode with intensity proportional to $\exp(-2b^2/w^2)$ and radius $w=2.5\um$.

Let $\lambda=794.98$ nm be the signal wavelength and $\sigma_0=3\lambda^2/(2\pi)$ the resonant cross section of a closed transition. The resonant signal cross section is $\sigma_{\rm sig}=\sigma_0/2$. The central resonant optical depth $d_0$ is therefore
\begin{equation}
 d_0=\sigma_{\rm sig}\int dz\,n_{\rm TF}(0,z)
 =\frac43\sigma_{\rm sig}n_0R_z
 =\frac{5N\sigma_{\rm sig}}{2\pi R_\perp^2}.
 \label{eq:od}
\end{equation}

Table~\ref{tab:parameters} lists the parameters for a photon bandwidth of 100~MHz, which give $d_0=140$. The optical-depth scan varies $N$ and the corresponding trap frequencies at fixed radii. The thermal-gas calculations use the same trap.

We place the communication atom beside the condensate and measure its axial position $z_a$ from the centre, with $z_a<0$ towards the input. The gap from the condensate surface balances the blockade, which favours a small gap, against the tweezer light shift and the overlap with the surrounding gas, which favour a large one (Secs.~\ref{sec:spatial} and \ref{sec:docking}). The docking position is
\begin{align}
 \mathbf r_a&=(d_c,0,z_a),\qquad g_{\rm gap}=2.5\um,\nonumber\\
 d_c&=R_\perp+g_{\rm gap}=6.5\um.
 \label{eq:gap}
\end{align}
We use $z_a=0$ as a reference and $z_a=-2\um$ for the phase-compensated link (Sec.~\ref{sec:spatial}). The transverse gap $g_{\rm gap}=d_c-R_\perp$ is defined at the cloud centre. The atom's tweezer propagates along $y$, perpendicular to both the optical propagation direction and the docking displacement. This choice avoids illuminating the long condensate axis with the diverging tweezer beam.

\subsection{ATS write and read}
\begin{figure*}[tbp]
\centering
\includegraphics[width=\textwidth]{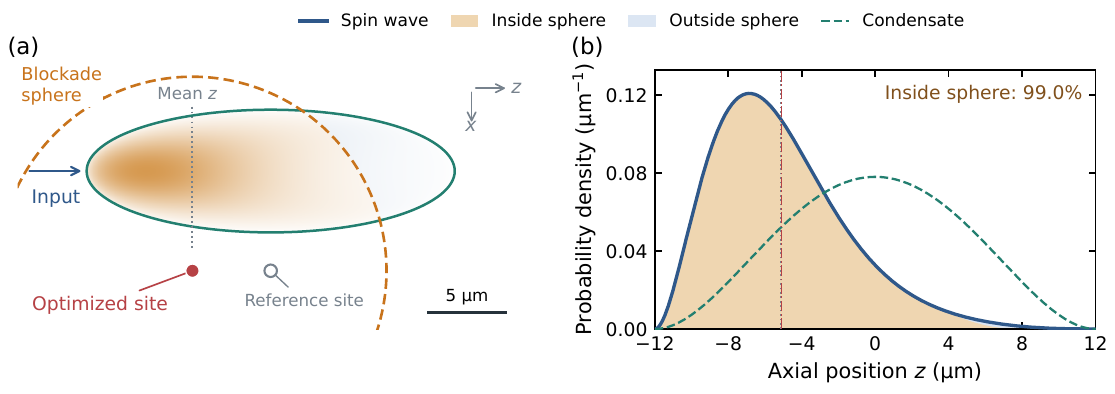}
\caption{Stored excitation and axial position maximizing $\FB$ for the uncorrected $75\ns$ gate for a photon bandwidth of 100~MHz ($d_0=140$). (a) Central slice ($y=0$) through the TF condensate (solid ellipse) and the blockade sphere (dashed arc) centred at $(x_a,z_a)=(6.5,-5.1)\,\mu\mathrm m$. The open marker denotes the centred reference site. Colour intensity scales with $\sqrt{\rho_h}$. (b) Axial probability density $\int dx\,dy\,\rho_h(x,y,z)$ (solid line) and normalized condensate profile (dashed line). The orange and blue areas give the fractions of the excitation inside and outside the blockade sphere, respectively, integrated in three dimensions. The dotted and dash-dotted lines mark the mean excitation position and optimized docking coordinate, which nearly coincide.}
\label{fig:spinwaveblockade}
\end{figure*}

We compute storage and readout by solving the linear Maxwell--Bloch equations for Gaussian signal and control pulses. Adiabatic~\cite{fleischhauer2000,fleischhauer2002}, Raman and ATS storage~\cite{gorshkov,bec_gorshkov2007free,bec_saglamyurek2018,bec_rastogi2019} all prepare a ground-state coherence whose spatial profile is set by the write process. In the weak-excitation limit, with condensate ground state $\ket G$ and density $n_g(\mathbf r)$, the spin-wave operator of mode $j$ is
\begin{align}
\hat S_j^\dagger&=\frac{1}{\sqrt{\mathcal N_j}}\int d^3r\, f_j(\mathbf r)e^{i\mathbf K_j\cdot\mathbf r}\hat\psi_{s_j}^\dagger\hat\psi_g,\label{eq:spinwave}\\
\mathcal N_j&=\int d^3r\,n_g(\mathbf r)|f_j(\mathbf r)|^2,\qquad\rho_j(\mathbf r)=\frac{n_g|f_j|^2}{\mathcal N_j}.
\end{align}
Here $j\in\{h,\nu\}$ labels the two spin-wave modes, $\hat\psi_g$ and $\hat\psi_{s_j}$ annihilate atoms in the reservoir and storage states, $\mathbf K_j$ is the spin-wave wavevector and $\mathcal N_j$ normalizes $\hat S_j^\dagger\ket G$. The excitation density $\rho_h$, which the gate samples, is set by the write field, whereas the gas density $n_g$ governs collisions and electron scattering. The written spin amplitude $S_{\rm w}(\mathbf r)$, with storage probability $\etaw=\int d^3r\,|S_{\rm w}|^2$, gives the excitation density $\rho_h=|S_{\rm w}|^2/\etaw$ shown in Fig.~\ref{fig:spinwaveblockade}. Absorption during the write pulse concentrates the excitation towards the entrance. The half $z<0$ contains $90.7\%$ of it, and its mean axial position is $\langle z\rangle_{\rm w}\simeq-5.1\um$.

\begin{table}[tbp]
\caption{Parameters of the main elongated design. Frequencies of the harmonic BEC trap are obtained from Eq.~\eqref{eq:trapTF}. The tweezer parameters set the separate confinement of the communication atom.}
\label{tab:parameters}
\begin{ruledtabular}
\begin{tabular}{@{}p{.60\columnwidth}p{.34\columnwidth}@{}}
Quantity & Value\\\hline
Condensed atoms $N$ & $18\,657$\\
TF radii $R_\perp,R_z$ & $4,12\um$\\
Signal waist $w$ & $2.5\um$\\
BEC frequencies $\omega_\perp/2\pi,\omega_z/2\pi$ & $80.34,26.78$ Hz\\
Transverse position $d_c$ and gap $g_{\rm gap}$ & $6.5\um$, $2.5\um$\\
Axial position $z_a$ (reference) & $0\um$\\
Axial position $z_a$ (link) & $-2\um$\\
Ensemble and target Rydberg manifolds & $100S_{1/2}$\\
Reference pulse $t_g$, $\Omega_a/2\pi$ & $75\ns$, $13.33\MHz$\\
Link pulse $t_g$, $\Omega_a/2\pi$ & $130\ns$, $7.69\MHz$\\
Each mapping pulse $t_\pi$; $\Omega_m/2\pi$ & $16.667\ns$; $30\MHz$\\
Tweezer depth $U_0/k_B$ & $100\uK$\\
Tweezer waist $w_0$; wavelength $\lambda_{\rm tw}$ & $0.8\um$; $852$ nm\\
Target temperature $T_a$; gas temperature $T_b$ & $5\uK$; $20\nK$\\
\end{tabular}
\end{ruledtabular}
\end{table}

The Rydberg gate modifies the stored spin wave and hence the fraction of light retrieved into the original optical mode (Sec.~\ref{sec:densityphase}). We therefore define photon collection as the projection of the retrieved field onto the mode $f$ of the readout without the Rydberg sequence, whose efficiency is the write--read efficiency $\etawr$,
\begin{equation}
\mathcal R_f[S_{\rm w}]=\sqrt{\etawr},
\label{eq:read}
\end{equation}
and retain the spatial spin amplitude through the gate. Transverse diffraction, not included here, is the main remaining correction, because the signal Rayleigh length is only about twice the condensate half-length.

\section{Spatially resolved local operation}
\subsection{Blockade and phase-matched return}\label{sec:blockade}
\label{sec:gate}
Because the stored excitation is delocalized, its interaction with the communication atom varies across the spin wave. The stored excitation is a coherent superposition of components in which one atom at position $\mathbf r$ occupies the storage state, with probability density $\rho_h(\mathbf r)$. After promotion, the component at $\mathbf r$ interacts with the communication atom at $\mathbf r_a$ through the isotropic Rydberg interaction
\begin{equation}
V(\mathbf r)=\frac{C_6}{|\mathbf r-\mathbf r_a|^6},\quad
r_b=\left(\frac{|C_6|}{\hbar\Omega_a}\right)^{1/6},\quad
\delta=\frac{V}{\hbar\Omega_a}.
\end{equation}
Because this interaction is diagonal in position, each component evolves independently, and the overlap of the evolved spin wave with the original one gives the amplitude retrieved into the original mode. The communication atom is the target of the gate. We take $\Omega_a$ real and positive and $C_6>0$, as for the repulsive $nS_{1/2}$ pairs considered here. In the target basis $\{\ket{1_a},\ket{r_a}\}$ and in a frame rotating at the drive frequency, the Hamiltonian is
\begin{equation}
\frac{H_a}{\hbar\Omega_a}=\begin{pmatrix}0&1/2\\1/2&\delta\end{pmatrix}.
\end{equation}
The target starts in its ground-state qubit level $\ket{1_a}$ and is driven for $t_g=2\pi/\Omega_a$, the duration of a resonant $2\pi$ pulse~\cite{jaksch,lukin,saffman,mueller}. We define its return amplitude $a_g$ and residual Rydberg amplitude $a_r$ by
\begin{equation}
e^{-iH_a t_g/\hbar}\ket{1_a}
=a_g(\delta)\ket{1_a}+a_r(\delta)\ket{r_a}.
\label{eq:targetevolution}
\end{equation}
The subscript $g$ refers to the target's ground state. Solving this two-level evolution gives
\begin{align}
a_g(\delta)&=e^{-i\pi\delta}
\left[\cos(\pi q)+i\frac{\delta}{q}\sin(\pi q)\right],\label{eq:ag}\\
a_r(\delta)&=-ie^{-i\pi\delta}\frac{\sin(\pi q)}q,
\qquad q=\sqrt{1+\delta^2}.
\end{align}
Thus an unblocked pulse gives $a_g(0)=-1$, whereas strong blockade gives $a_g\to1$. Decay of the target Rydberg state during the pulse is included in the no-jump approximation. With $\gamma_a$ the population decay rate of $\ket{r_a}$, the effective Hamiltonian is $H_a-i\hbar\gamma_a\ket{r_a}\bra{r_a}/2$, and the amplitudes follow by replacing $\delta$ with $\delta-i\gamma_a/(2\Omega_a)$. We write them as $a_g(\delta;\gamma_a)$ and $a_r(\delta;\gamma_a)$. The decay probability is $1-|a_g|^2-|a_r|^2$.

Let $\varphi(\mathbf r)=S_{\rm w}(\mathbf r)/\sqrt{\etaw}$ be the normalized spin-wave amplitude before the gate, with $|\varphi|^2=\rho_h$. When the target returns to $\ket{1_a}$, the amplitude becomes $\varphi'(\mathbf r)=a_g[\delta(\mathbf r)]\varphi(\mathbf r)$, and its overlap with the original spin wave is
\begin{equation}
A=\int d^3r\,\varphi^*(\mathbf r)\varphi'(\mathbf r)=\int d^3r\,\rho_h(\mathbf r)a_g[\delta(\mathbf r)].
\label{eq:A}
\end{equation}
Because $a_g$ varies across the spin wave, $|A|^2$ is smaller than the probability that the target returns to $\ket{1_a}$, $\int d^3r\,\rho_h|a_g|^2$, and the difference corresponds to excitation transferred to spin-wave modes orthogonal to the input one. For the centred reference site ($z_a=0$) and the spin wave in Fig.~\ref{fig:spinwaveblockade}, with ideal mapping and in the absence of decay and density shifts, the target returns to $\ket{1_a}$ with probability $95.8\%$, but the joint probability of return to the original mode is $|A|^2=86.7\%$. The remaining $9.1\%$ is in orthogonal modes.

\subsection{Density-dependent phase}\label{sec:densityphase}
The overlap $A$ includes only the interaction of the promoted excitation with the communication atom. The promoted atom, however, is a Rydberg atom inside a dense gas, and scattering of the Rydberg electron off the ground-state atoms within its orbit shifts its energy in proportion to the local condensate density. Because the density varies across the spin wave, this shift imprints a position-dependent phase that survives demotion and reduces the overlap with the original mode. This effect limits the usable condensate density and hence, at fixed geometry, the optical depth.

Approximating the electron--atom interaction by a Fermi pseudopotential and treating the condensate density as constant over the Rydberg orbit, the energy shift of a Rydberg atom with ionic core at $\mathbf r$ is $h\nu_B(\mathbf r)$, with
\begin{equation}
\nu_B(\mathbf r)=\frac{\hbar a_e}{m_e}n_c(\mathbf r),
\label{eq:shift}
\end{equation}
where $a_e$ is the electron--atom scattering length and $m_e$ is the electron mass. We use $a_e=-11.9a_0$, with $a_0$ the Bohr radius, as an effective, spin-independent model parameter.

A spatially constant part of Eq.~\eqref{eq:shift} is included in the mapping-laser frequency and the final local phase calibration. The remaining part varies across the spin wave, so components at different positions accumulate different phases, which remain in the stored mode after demotion. If mapping were instantaneous and the excitation remained in $R$ for a time $t$, the overlap of Eq.~\eqref{eq:A} would become
\begin{equation}
A=\int d^3r\,\rho_h(\mathbf r)\,a_g[\delta(\mathbf r)]\,e^{-i2\pi[\nu_B(\mathbf r)-\bar\nu_B]t},
\label{eq:phase}
\end{equation}
where $\bar\nu_B=\int\rho_h\nu_B\,d^3r$. In the numerical calculation we propagate the finite mapping and target pulses. Within this model the shift is independent of the principal quantum number, because a larger orbit encloses more atoms at a proportionally lower electron density. Beyond it, $n$ changes the orbit size relative to the density variation and the molecular spectrum, neither of which is captured by a single scattering length.

Equation~\eqref{eq:phase} describes a coherent change of the spatial mode, which can in principle be reversed. Molecular binding, excitation of the surrounding gas and irreversible scattering instead entangle the excitation with the gas. They require a microscopic treatment~\cite{schlagmueller2016,liebisch2016,camargo,engel} and cannot be removed by correcting a common optical phase.

\begin{figure}[tbp]
\centering\includegraphics[width=\columnwidth]{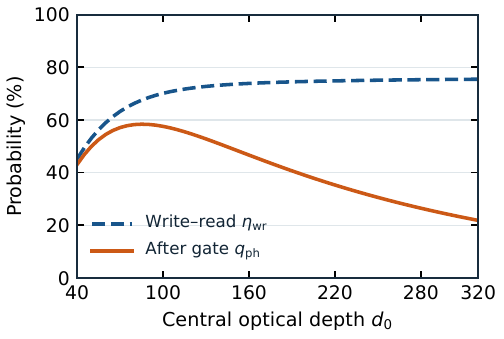}
\caption{Photon collection probability as a function of central optical depth $d_0$ for a photon bandwidth of 100~MHz. The dashed curve shows the write--read efficiency $\etawr$ without the Rydberg sequence; the solid curve shows the collection probability $\qph$ after the sequence, restricted to the atomic qubit-return channel without Rydberg decay. Both probabilities are defined per incident photon. Optical depth is varied through the atom number at fixed condensate dimensions. Increasing optical depth improves the write--read efficiency, but the density-dependent Rydberg phase eventually reduces mode-matched collection after the gate.}\label{fig:depth}
\end{figure}

Figure~\ref{fig:depth} illustrates the effect of this phase on retrieval. For a photon bandwidth of 100~MHz, doubling $d_0$ from 140 to 280 at fixed radii raises $\etawr$ from $73.2\%$ to $75.3\%$, yet the collection probability after the gate, $\qph$ (Sec.~\ref{sec:collection}), falls from $50.8\%$ to $26.5\%$, because the spatial variation of the Rydberg phase grows with density.

\subsection{Finite coherent promotion and demotion}\label{sec:finitefull}
The amplitudes of Sec.~\ref{sec:blockade} assume complete promotion and demotion. With finite pulses, part of the excitation can remain in $\ket s$ during the target pulse. This part does not block the target, and its amplitude adds coherently to that of the promoted part. For a uniform promotion probability $\eta$ and pulses that are exact inverses, the return amplitudes for the target states $0_a$ and $1_a$ are
\begin{equation}
c_0=1,\qquad c_1=(1-\eta)B_0+\eta a_g,
\label{eq:partial}
\end{equation}
where $B_0=a_g(0;\gamma_a)$ is the return amplitude of an unblocked target. In general we propagate the promotion and demotion pulses with the local complex detuning $\epsilon(\mathbf r)=2\pi[\nu_B(\mathbf r)-\bar\nu_B]-i\gamma_h/2$, where $\gamma_h=1/\tau_h$ is the decay rate of the ensemble Rydberg excitation, and include the evolution of the Rydberg component during the target pulse. After a target $Z_a$ correction, projection onto the input memory mode gives
\begin{equation}
K_0=\diag(1,-B_0,C_0,-C_1),
\label{eq:K0}
\end{equation}
where $C_j=\int d^3r\,\rho_hc_j$ and $c_j(\mathbf r)$ are the local return amplitudes. With no condensate shift, no decay and complete blockade, ideal promotion and demotion give $K_0=\CZ$.

We use $\Omega_m/2\pi=30\,\mathrm{MHz}$, square pulses of $16.7\,\mathrm{ns}$ with opposite optical phases and matched spatial phases, so that demotion restores the spin-wave wavevector, and $\tau_h=\tau_a=150\us$. Promotion then succeeds with probability above $99.8\%$, and the admixture in Eq.~\eqref{eq:partial} is negligible. The dominant effect of the density shift is the phase accumulated in $\ket R$ during the target pulse, which mainly reduces the projection onto the input mode and hence the collection probability.

\subsection{Gate fidelity and memory loss}
We evaluate the gate conditioned on accepted outcomes, $\mathcal E_{\rm acc}(\sigma)=\sum_\alpha K_\alpha\sigma K_\alpha^\dagger$, where $\sigma$ is the density operator of the memory and atomic qubits, in the basis $\{\ket{0_h0_a},\ket{0_h1_a},\ket{1_h0_a},\ket{1_h1_a}\}$, and $K_\alpha$ are the Kraus operators of accepted outcomes. Without decay events the only operator is $K_0$ of Eq.~\eqref{eq:K0}, which selects the input memory mode and the atomic logical subspace, with average return probability $p_0=\Tr(K_0^\dagger K_0)/4$. We exclude radiative decays even when they return the atom to a logical state. For a finite target position distribution we average the maps as a classical mixture. We report the conditional Choi--Jamio{\l}kowski fidelity with respect to $\CZ=\diag(1,1,1,-1)$,
\begin{equation}
\FCJ=\frac{\sum_\alpha|\Tr(\CZ^\dagger K_\alpha)|^2}{4\sum_\alpha\Tr(K_\alpha^\dagger K_\alpha)},
\label{eq:f}
\end{equation}
which is unity when every accepted operation is proportional to the ideal gate, irrespective of the acceptance probability.

Memory loss acts differently in the two encodings. In the occupation encoding, an excitation survival probability $\eta_\ell$ gives the amplitude-damping operators
\begin{align}
L_0&=\ket{0_h}\bra{0_h}+\sqrt{\eta_\ell}\ket{1_h}\bra{1_h},\\
L_1&=\sqrt{1-\eta_\ell}\ket{0_h}\bra{1_h}.
\label{eq:occupationloss}
\end{align}
Loss then leaves the logical vacuum and is flagged only if the protocol requires detection of the excitation. In the two-mode encoding, loss takes the state outside the code space.

\subsection{From the local amplitudes to a collected photon}\label{sec:collection}
The optical measurement projects onto the collected field. We therefore apply the readout functional of Eq.~\eqref{eq:read} to the spin wave left by each atomic branch, $c_0S_{\rm w}$ and $c_1S_{\rm w}$ (Sec.~\ref{sec:finitefull}), obtaining
\begin{equation}
t_0=\mathcal R_f[c_0S_{\rm w}],\qquad
 t_1=\mathcal R_f[c_1S_{\rm w}].
\label{eq:collected}
\end{equation}
For an atom initially in $\ket{+_a}=(\ket{0_a}+\ket{1_a})/\sqrt2$, the unnormalized atomic states for an empty input and a collected photon, respectively, are
\begin{equation}
\ket{v_0}=\frac{\ket{0_a}-B_0\ket{1_a}}{\sqrt2},\qquad
\ket{v_1}=\frac{t_0\ket{0_a}-t_1\ket{1_a}}{\sqrt2}.
\label{eq:vectors}
\end{equation}
The local collection probability is
\begin{equation}
\qph=\braket{v_1}{v_1}=\frac{|t_0|^2+|t_1|^2}{2}.
\label{eq:collection}
\end{equation}
The amplitudes $t_0,t_1$ include writing, the Rydberg evolution and retrieval; $p_0$ is therefore not a separate factor in Eq.~\eqref{eq:collection}.

The two-node calculation in Sec.~\ref{sec:singlelink} uses $\ket{v_0}$ and $\ket{v_1}$ to obtain the heralded atomic state and its conditional Bell fidelity $\FB$.

\section{Performance at two bandwidths}\label{sec:results}
\subsection{Selected operating points}
\begin{figure*}[tbp]
\centering
\includegraphics[width=\textwidth]{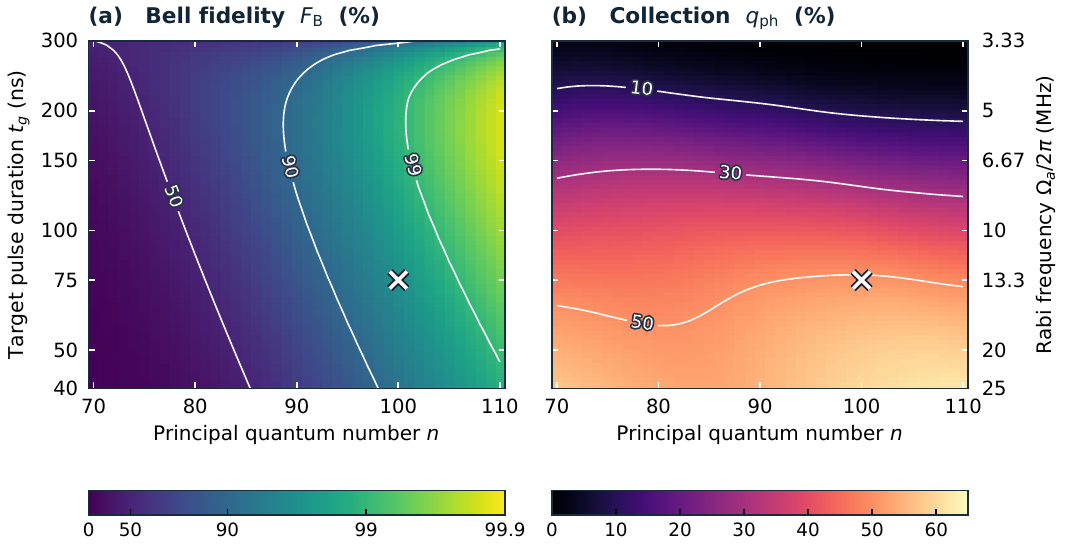}
\caption{Target-pulse scan for a photon bandwidth of $100\MHz$ at $d_0=140$. (a) Conditional Bell fidelity $\FB$ on a nonlinear colour scale. (b) Photon collection probability $\qph$. Contour labels are percentages. The left and right axes give the duration and Rabi frequency of the same $2\pi$ pulse, $\Omega_a/2\pi=1/t_g$. Each column corresponds to an integer $n$ with $C_6(n)$ from Sec.~\ref{sec:levels}. Both panels include finite mapping pulses, the contact shift and $150\us$ lifetimes. Crosses mark $100S$ and $t_g=75\ns$.}
\label{fig:maps}
\end{figure*}

We vary optical depth, condensate dimensions, signal waist and Rydberg pulse parameters using Gaussian optical controls. Table~\ref{tab:results} lists two operating points at fixed condensate dimensions and different atom numbers. Figure~\ref{fig:maps} shows how we choose the target pulse for a photon bandwidth of 100~MHz. The scan uses the uncorrected spin wave.

\begin{table*}[tbp]
\caption{Uncompensated gate with a TF condensate and a target fixed at the tweezer focus. Both bandwidths use $R_\perp=4\um$, $R_z=12\um$, $w=2.5\um$, $g_{\rm gap}=2.5\um$, $100S_{1/2}$ levels, a 75 ns target pulse and two 16.7 ns mapping pulses. $\etaw$ is storage, $\etawr$ is optical write--read without the Rydberg sequence, and $\qph$ is collection after that sequence. $\FCJ$ is the conditional two-qubit process fidelity after projection onto the written spin mode; $\FB$ is the distinct conditional Bell fidelity after the optical measurement. Rydberg loss products are excluded from both conditional quantities.}
\label{tab:results}
\begin{ruledtabular}
\begin{tabular}{lrr}
Quantity & $B=100\MHz$ & $B=200\MHz$\\
\hline
 Docking position $(x_a,z_a)$ ($\mu$m) & $(6.5,0)$ & $(6.5,0)$\\
Atom number $N$ & 18\,657 & 23\,987\\
Peak density $n_0$ ($10^{13}\,\mathrm{cm}^{-3}$) & 5.80 & 7.46\\
Central optical depth $d_0$ & 140 & 180\\
Peak optical control $\Omega_c^{\rm pk}/2\pi$ (MHz) &120.4&240.9\\
Storage $\etaw$ (\%) & 85.44 & 77.49\\
Optical write--read $\etawr$ (\%) & 73.22 & 59.10\\
Collection after Rydberg $\qph$ (\%) & 50.79 & 30.16\\
Conditional gate $\FCJ$ (\%) & 98.39 & 98.13\\
Conditional atomic Bell $\FB$ (\%) & 96.83 & 97.49\\
\end{tabular}
\end{ruledtabular}
\end{table*}

For a photon bandwidth of 100~MHz at $d_0=140$, the write probability is $85.4\%$. Backward readout gives $\etawr=73.2\%$ without the gate and $\qph=50.8\%$ with it, at $\FB=96.83\%$. Promotion alone succeeds with probability above $99.8\%$. During the gate, however, the excitation samples an rms frequency spread of $0.93$ MHz in the contact model. The resulting phase variation and the position dependence of the blockade redistribute the excitation among spatial modes. Only the part that couples back to the selected optical mode contributes to $\qph$.

For a photon bandwidth of 200~MHz, the selected operating point at $d_0=180$ gives $\etawr=59.1\%$ and $\qph=30.2\%$, with $\FB=97.49\%$ (Table~\ref{tab:results}).

These results use the TF density and a point-like atom at the tweezer focus.\label{sec:gpcheck} With the GP density of Sec.~\ref{sec:docking} and an average over the thermal wavepacket of the atom at $5\uK$, a photon bandwidth of 100~MHz gives $\qph=48.7\%$ and $\FB=97.21\%$.

\subsection{Rydberg pulse duration and density shift}\label{sec:pulseduration}

At short $t_g$ the target Rabi frequency approaches the interaction shift in weakly blockaded regions. Lengthening the target $2\pi$ pulse increases the blockade radius only as $t_g^{1/6}$, whereas the phase difference between two points in the spin wave grows linearly with $t_g$. We choose $n=100$ and $t_g=75\ns$ for the uncorrected gate [crosses in Fig.~\ref{fig:maps}].

The uncertainty in the electron-scattering strength exceeds the numerical discretization error. To assess this uncertainty, we rescale Eq.~\eqref{eq:shift} by $\zeta$, keeping the optical design fixed and recalibrating the mean mapping detuning. For a photon bandwidth of 100~MHz, collection changes from $70.5\%$ at $\zeta=0$ to $50.8\%$ at $\zeta=1$ and $19.7\%$ at $\zeta=2$.

\subsection{Compensation of the density-dependent phase}\label{sec:phasecomp}
The phase imprinted by the density shift is deterministic and follows the condensate density. For a TF profile the density is an inverted parabola, so that, apart from a uniform term, the phase accumulated in $\ket R$ is quadratic in the three coordinates. Its amplitude is proportional to the time spent in $\ket R$, $t_g+t_\pi$, where $t_\pi$ is the duration of each mapping pulse. A quadratic phase acts on the spin wave as a lens, and the retrieved field no longer matches the collection mode.

This phase can be cancelled by imprinting the opposite quadratic phase on the spin wave before promotion, while the excitation is still in the ground-state manifold. Off-resonant light shifts $\ket s$ relative to $\ket g$ in proportion to the local intensity, and a light pulse therefore imprints a phase that follows its intensity profile~\cite{parniak2019stark}. The required intensity vanishes at the centre of the condensate and grows quadratically away from it. A first-order Hermite--Gaussian beam with its nodal plane through the centre of the condensate has this profile along one direction. We therefore model three such pulses, one for each coordinate, applied in succession before the final docking move. Each pulse lasts $100\ns$, so the compensation adds $300\ns$ to the sequence. Each pulse contains two frequency components on the D1 line, one that shifts $\ket s$ and one that cancels the residual shift of $\ket g$.

\begin{figure}[tbp]
\centering\includegraphics[width=\columnwidth]{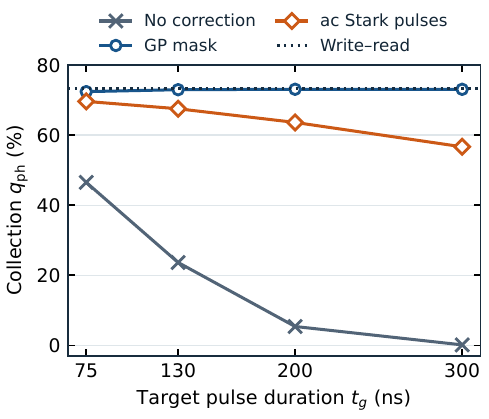}
\caption{Collection probability $\qph$ as a function of the target pulse duration $t_g$ for a photon bandwidth of 100~MHz, with the GP density and a $5\uK$ target at $z_a=-2\um$. Crosses show the gate without compensation, open circles an ideal phase mask that follows the GP density, and diamonds the shaped ac Stark pulses. The dotted line marks $\etawr=73.3\%$ without the gate. Lines guide the eye.}
\label{fig:phasecollection}
\end{figure}

Figure~\ref{fig:phasecollection} compares the collection probability with and without compensation, for a photon bandwidth of 100~MHz with the GP density and a $5\uK$ target at $(x_a,z_a)=(6.5,-2)\um$. Without compensation, $\qph$ falls from $46.5\%$ at $t_g=75\ns$ to $23.7\%$ at $130\ns$ and $5.4\%$ at $200\ns$. An ideal phase mask that follows the GP density gives $72.9\%$ at $130\ns$, close to the write--read efficiency $\etawr=73.3\%$ without the gate. The density-dependent phase therefore accounts for nearly all of the collection lost in the gate. The optical pulses give $\qph=67.5\%$ and $\FB=99.79\%$ at $130\ns$, compared with $69.6\%$ and $99.39\%$ at $75\ns$. The longer pulse improves the blockade at a cost of $2.1$ percentage points in collection. These fidelities do not include scattering from the intermediate state during the target pulse, estimated in Sec.~\ref{sec:requirements} at about $0.38\%$ per pulse. Such scattering can corrupt the atomic qubit without preventing the herald.

The compensation pulses scatter the stored excitation with a probability of $3.6\%$ at $130\ns$, which grows with $t_g+t_\pi$ and reaches $11.3\%$ at $500\ns$, where the collection drops to $39.7\%$. The reservoir atoms scatter $1.12$ photons per sequence at $130\ns$, an effect that the model does not follow. The compensation corrects neither the spatial variation of $a_g$ nor the entanglement with the gas.

\subsection{Choice of docking position}\label{sec:spatial}

The docking position sets the strength of the blockade across the spin wave. We first scan the axial and transverse coordinates for the uncompensated $75\ns$ gate at a photon bandwidth of $100\MHz$ (Table~\ref{tab:results}), holding the spin wave and pulse parameters fixed.

Along the axis, absorption concentrates the written spin wave towards the input side of the condensate, and its mean position is $\langle z\rangle_{\rm w}\simeq-5.1\um$ [Fig.~\ref{fig:spinwaveblockade}(a)]. At fixed transverse position $x_a=6.5\um$, shifting the communication atom to $z_a=-5.1\um$ maximizes the conditional Bell fidelity in our axial scan. It raises $\FB$ from $96.83\%$ to $99.81\%$, while photon collection decreases from $50.8\%$ to $45.3\%$. At this site the blockade sphere, of radius $r_b=12.65\um$ for $V=\hbar\Omega_a$, encloses $99.0\%$ of the written excitation, slightly more than the $98.4\%$ enclosed at the centred site. The enclosed fraction alone therefore does not set the fidelity. Moving the atom towards the input side strengthens the blockade where most of the excitation resides.

In the transverse direction, the Bell fidelity is more sensitive to the docking gap than the collection probability. Moving the atom from $g_{\rm gap}=1.5\um$ to $4\um$ weakens the blockade and lowers $\FB$ from $98.3\%$ to $92.1\%$, while $\qph$ changes from $50.7\%$ to $49.8\%$.

The docking position therefore mainly determines the fidelity, through the strength of the blockade where most of the excitation resides. The collection is limited by the density-dependent phase and changes by about one percentage point over the transverse scan. A smaller gap improves the blockade but brings the atom and its tweezer closer to the gas.

For the phase-compensated gate, Table~\ref{tab:linksite} compares changing the pulse duration with moving the atom towards the input. At $t_g=130\ns$, moving from $z_a=0$ to $-2\um$ raises $\FB$ from $99.14\%$ to $99.79\%$ while reducing $\qph$ by only $0.56$ percentage points. At the centred site, extending the pulse to $181\ns$ gives $\FB=99.54\%$ and reduces the intrinsic rate to $1.174\MHz$. We therefore use $z_a=-2\um$ and $t_g=130\ns$ for the stationary link.

\begin{table}[tbp]
\caption{Phase-compensated link at a photon bandwidth of $100\MHz$ with Gaussian ATS controls, the GP density and a $5\uK$ target at $x_a=6.5\um$. Negative $z_a$ denotes displacement towards the input. The intrinsic rate $R_{\rm seq}$ assumes stationary atoms.}
\label{tab:linksite}
\begin{ruledtabular}
\begin{tabular}{rrrrr}
$z_a$ ($\mu$m) & $t_g$ (ns) & $\qph$ (\%) & $\FB$ (\%) & $R_{\rm seq}$ (MHz)\\\hline
$0$  & 130 & 68.05 & 99.14 & 1.338\\
$-1$ & 130 & 67.89 & 99.58 & 1.335\\
$\mathbf{-2}$ & \textbf{130} & \textbf{67.49} & \textbf{99.79} & \textbf{1.328}\\
$0$  & 181 & 65.66 & 99.54 & 1.174\\
$0$  & 200 & 64.57 & 99.62 & 1.116\\
\end{tabular}
\end{ruledtabular}
\end{table}

\section{Docking in the condensate environment}\label{sec:docking}
\subsection{Gas density at the docking site}
The docked atom sits outside the TF surface, where the TF density vanishes but the gas density does not. Two components remain there, the tail of the condensate wavefunction and the thermal cloud. Their density at the position of the atom sets the collision rate evaluated in Sec.~\ref{sec:collisions}. We compute both for the trap parameters in Table~\ref{tab:parameters}, before the tweezer perturbs the gas. We evaluate the transverse scan at $z_a=0$ and also check the site used for the stationary link.

For the condensate we solve the axisymmetric GP equation~\cite{dalfovo} for the same $N$ and trap frequencies. The chemical potential is $\mu/h=457.14$ Hz and the peak density is $n_c(0)=5.87\times10^{13}\,\mathrm{cm}^{-3}$. The surface on which the trap potential $V_t$ equals $\mu$, the GP turning surface, has radii $R_{\perp,\mu}=4.059\um$ and $R_{z,\mu}=12.177\um$. At $d_c=6.5\um$, the shortest distance to this surface is $2.441\um$ at $z_a=0$ and $2.493\um$ at $z_a=-2\um$. The optical survey uses the TF approximation, and Sec.~\ref{sec:gpcheck} checks the selected operating point with the GP density.

\begin{figure}[tbp]
\centering\includegraphics[width=\columnwidth]{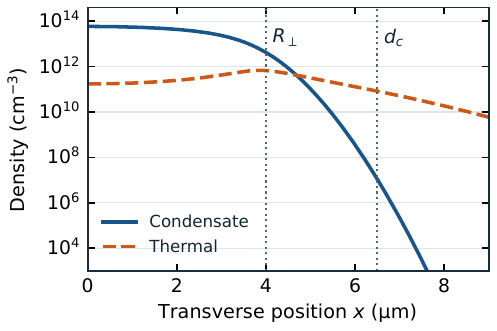}
\caption{Condensate and thermal densities along $z=y=0$ for the trap of Table~\ref{tab:parameters}. The GP solution resolves the tail omitted by the TF profile; the Hartree--Fock temperature is 20 nK. Vertical lines mark $R_\perp=4\um$ and $d_c=6.5\um$.}
\label{fig:haloprofile}
\end{figure}

For the thermal cloud we use the semiclassical Hartree--Fock density~\cite{dalfovo} in the fixed GP density, without thermal back-action. At a gas temperature $T_b=20\nK$ it contains about $1.26\times10^3$ atoms and extends well beyond the condensate tail (Fig.~\ref{fig:haloprofile}).

We average both densities over the thermal wavepacket of the atom in the tweezer, with rms widths $(\sigma_x,\sigma_y,\sigma_z)=(0.090,0.373,0.090)\um$. At $g_{\rm gap}=2.5\um$ and $z_a=0$ this gives $\bar n_c\simeq1.2\times10^7\,\mathrm{cm}^{-3}$ and $\bar n_{\rm th}\simeq8.2\times10^{10}\,\mathrm{cm}^{-3}$. The gas at the docking site is therefore almost entirely thermal, at a density nearly three orders of magnitude below the peak condensate density. The condensate tail is negligible there.

\subsection{Tweezer orientation and light at the condensate surface}
The tweezer that holds the communication atom also attracts the condensate atoms. A light shift comparable to the chemical potential at the condensate surface would deform the condensate. We therefore compare the tweezer potential $U_{\rm tw}$ on the GP turning surface with $\mu$, for a Gaussian beam of depth $U_0$ focused at the docking site, including its divergence~\cite{grimm}. At $g_{\rm gap}=2.5\um$ and $z_a=0$, a beam propagating along $y$ gives $\max|U_{\rm tw}|/\mu=2.9\times10^{-4}$. The maximum need not lie in the focal plane. For a beam along $z$ the ratio is approximately $19$, because the diverging beam illuminates the ends of the condensate. We therefore orient the tweezer along $y$, for which the perturbation of the condensate is negligible.

\subsection{Collisions, focusing and possible loading}\label{sec:collisions}
A collision with a gas atom during docking can remove the communication atom or dephase its qubit. We estimate the encounter rate from the thermal density at the docking site, first for the unperturbed gas and then including the attraction of the gas atoms by the tweezer.

For the unperturbed gas, the elastic rate is $\Gamma_{\rm el}=\bar n_{\rm th}\langle\sigma(v)v\rangle$, where $v$ is the relative speed and $\sigma(v)$ the elastic cross section. A representative $s$-wave scattering length with its finite-energy correction gives $\Gamma_{\rm el}\simeq1.9\,\mathrm{s}^{-1}$. The probability of loss or qubit decoherence per encounter depends on the interhyperfine scattering channels and inelastic rates~\cite{egorov}.

The attractive tweezer accelerates gas atoms towards the focus and increases this rate. A stationary collisionless estimate in which all unbound incoming directions are populated gives $521\,\mathrm{s}^{-1}$ at $z_a=0$ and $505\,\mathrm{s}^{-1}$ at $z_a=-2\um$. If this distribution is established for $20\us$, the encounter probability is about $1.0\%$. The distribution during docking depends on angular access, travel times and the approach, staging and withdrawal of the tweezer.

The tweezer can also capture gas atoms. A stationary conservative potential cannot capture an initially unbound particle, but switching or moving the trap changes its energy. At the centred site, an average of 16.5 thermal atoms across the full beam have a kinetic energy $E_{\rm kin}$ such that $E_{\rm kin}+U_{\rm tw}<0$ immediately after switch-on. The probability of loading an occupied tweezer depends on the subsequent motion, collisions and the dynamical response of the condensate~\cite{diener}.

In the unperturbed gas, collisions are therefore negligible on the timescale of the gate. With focusing, the encounter probability reaches the percent level for a residence time of $20\us$, so the atom should spend as little time as possible near the condensate. Loading the tweezer away from the gas and species- or state-selective repulsive potentials may reduce these effects further. Measuring heating, additional loading and qubit coherence of a preloaded tweezer as functions of the hold time would test these estimates.

\section{Heralded entanglement between processor nodes}\label{sec:network}
\subsection{A single excitation linking two atomic registers}\label{sec:singlelink}
\begin{figure*}[tbp]
\centering\includegraphics[width=\textwidth]{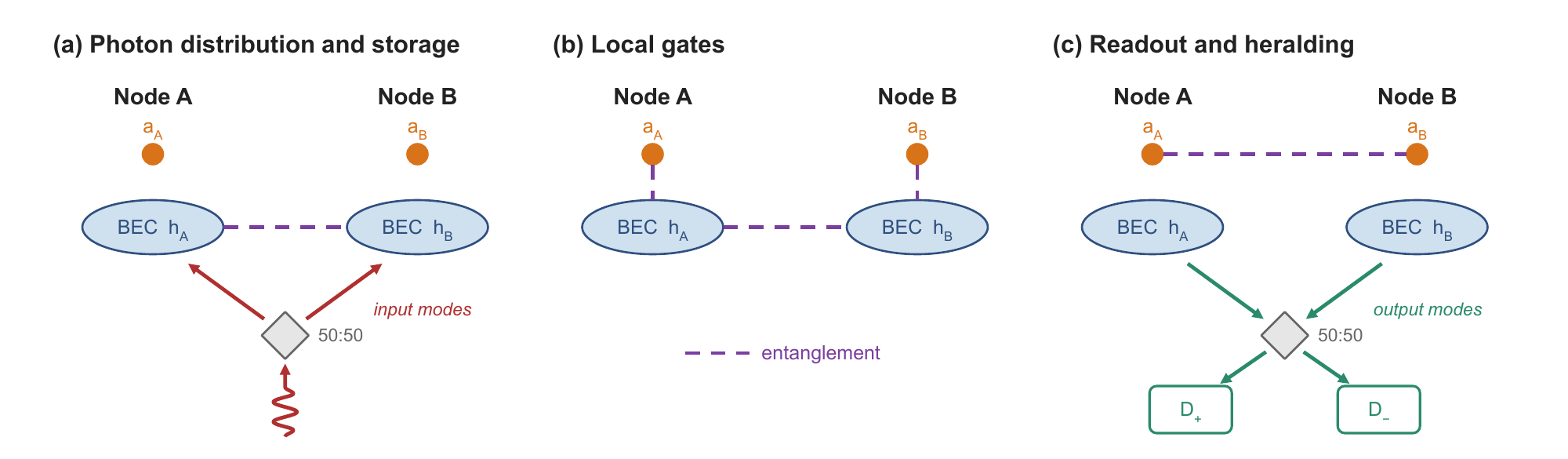}
\caption{Heralded entanglement of two communication atoms with a single photon. (a) The photon is split on a beam splitter and stored in the condensates of nodes $A$ and $B$, which entangles the two memories. (b) The local gates entangle each communication atom with its memory. (c) The memories are read out into output modes that interfere on a second beam splitter. A click in detector $D_+$ or $D_-$ heralds an entangled state of the two atoms. Dashed lines indicate entanglement.}
\label{fig:twonode}
\end{figure*}

We now describe remote entanglement distribution between two communication atoms, based on the described BEC--single-atom gate and on a travelling single photon (Fig.~\ref{fig:twonode}). We consider two nodes $A$ and $B$, each with a collective memory $h$ and a communication atom $a$ prepared in $\ket{+_a}$, with $\ket{\pm_a}=(\ket{0_a}\pm\ket{1_a})/\sqrt2$. A single photon is divided coherently between the two memory inputs and stored, so that the two memories share one excitation [Fig.~\ref{fig:twonode}(a)]. Alternatively, a shared excitation can be prepared using heralded ensemble protocols~\cite{dlcz,bec_simon2007}. Each node then performs the gate of Eq.~\eqref{eq:occupationCZ}, as described in Sec.~\ref{sec:sequence}, which changes $\ket{+_a}$ to $\ket{-_a}$ at the node that holds the excitation [Fig.~\ref{fig:twonode}(b)]. Finally, the memories are read out into indistinguishable optical modes that interfere on a balanced beam splitter with a detector at each output [Fig.~\ref{fig:twonode}(c)], which erases the which-path information. For an ideal gate, a detection leaves the communication atoms in the state
\begin{equation}
\ket{\beta_\pm}=\frac{\ket{-_A+_B}\pm e^{i\Phi}\ket{+_A-_B}}{\sqrt2},
\label{eq:bell}
\end{equation}
depending on the output port of the beam splitter from which the photon emerged. Here $\Phi$ includes preparation, storage, control and propagation phases. Both outputs are usable, and a known detector outcome and a stabilized $\Phi$ specify the local correction.

For the gate of Sec.~\ref{sec:finitefull} the heralded state differs from Eq.~\eqref{eq:bell}, because the atom at the node that held the excitation returns with different amplitudes in $\ket{0_a}$ and $\ket{1_a}$ (Sec.~\ref{sec:collection}). We characterize the link by the probability $P_{\rm B}$ per shared photon of a click in either output, and by the fidelity $\FB$ of the heralded atomic state with $\ket{\beta_\pm}$, averaged over the two outputs. Both refer to events in which the photon is collected in the chosen mode and both atoms end in the qubit subspace without Rydberg decay. A click alone cannot verify the atomic return or exclude a radiative decay. For balanced identical nodes, $P_{\rm B}=\qph(1+|B_0|^2)/2$. Because one photon is shared, $\qph$ enters only once, and since $|B_0|^2\simeq1$ the heralding probability is $P_{\rm B}\simeq\qph$. At a photon bandwidth of $100\MHz$, the centred, uncompensated $75\ns$ gate gives $P_{\rm B}\simeq48.7\%$ and $\FB=97.21\%$ with the GP density and a thermal target. For the compensated $130\ns$ gate at $z_a=-2\um$, we obtain $P_{\rm B}\simeq67.5\%$ and $\FB=99.79\%$ (Table~\ref{tab:linksite}).

The main sources of infidelity beyond the gate itself are the same as in other single-photon protocols. They are unequal transmission of the two arms, imperfect overlap of the retrieved wavepackets, noise of the phase $\Phi$, and false heralds from control-induced photons, multiphoton inputs and dark counts. The values above include neither these effects nor the intermediate-state scattering estimated in Sec.~\ref{sec:requirements}.

The detection consumes the shared excitation and leaves a Bell pair, which can be used with local gates for teleportation or for a parity measurement on data qubits in the two registers~\cite{bec_jiang2007,main2025}, as required for operations between encoded modules~\cite{sinclair2025}. Only the communication atoms interact with the optical memories. The data qubits remain in their registers, so a failed attempt does not affect them. After a successful herald, the communication atoms return to their processors with the entanglement stored in their qubit states.

\subsection{Entanglement generation rate}
The rate of heralded pairs is the attempt rate multiplied by the success probability per attempt. We first give the general expression for a link between two nodes, and then the limit set by the optical and Rydberg sequence alone. Let $R_{\rm att}$ be the attempt rate and $p_s$ the probability of producing the one-photon input. For symmetric nodes, let $\eta_{\rm in}$ describe distribution from the source to a memory, $\eta_{\rm out}$ transmission from a memory to the interferometer, $\eta_{\rm conv}$ the product of frequency-conversion efficiencies along one path, and $\eta_d$ the detection efficiency. Then
\begin{equation}
R_{\rm B}=R_{\rm att}\,p_s\,\eta_{\rm in}\eta_{\rm out}\eta_{\rm conv}\eta_d\,P_{\rm B}.
\label{eq:rate}
\end{equation}
The factor $P_{\rm B}$ enters once because one photon is shared. For a source and detectors at the midpoint between nodes separated by $L$, and a fibre attenuation $\alpha$ in dB per unit length, $\eta_{\rm in}\eta_{\rm out}=10^{-\alpha L/10}$. If the shared excitation is instead prepared directly in the memories by a heralded protocol, $\eta_{\rm in}$ drops out of the success probability, and the preparation rate of that resource limits $R_{\rm att}$.

For communication atoms that travel between the register and the condensate, $R_{\rm att}$ is set by docking, trap switching, optical reset, cooling, atom return and herald propagation, in addition to the optical sequence. The BEC stores the excitation during the final docking move, and the communication atoms retain their qubit states until the herald arrives. Several communication atoms could buffer successful pairs while further attempts are made, provided that they dock in turn at the same optical memory.

For an elementary quantum repeater link, the processor registers are not needed and each communication atom can be held beside its BEC, shielded from the optical fields used for storage, phase compensation and readout. For a Gaussian photon of bandwidth $B$, we allow $12\sigma_t$ each for writing and readout, where $\sigma_t=\sqrt{2\ln 2}/(2\pi B)$. At $z_a=-2\um$, $B=100\MHz$ and $t_g=130\ns$, the optical windows, the three ac Stark pulses and the Rydberg sequence give $T_{\rm seq}=24\sigma_t+463.33\ns\simeq508.3\ns$. Accepting clicks at either output gives $P_{\rm B}\simeq0.6748$ and $\FB=99.79\%$. For a deterministic source, ideal transmission and detection, and one attempt per sequence, Eq.~\eqref{eq:rate} gives the intrinsic rate $R_{\rm seq}=P_{\rm B}/T_{\rm seq}=1.328\MHz$. This estimate excludes preparation, reset and herald propagation.

\subsection{Link with two photons}
The single-photon link requires a stable optical phase $\Phi$ between the nodes. An alternative that avoids this requirement uses one photon from each node. Each node stores a photonic qubit encoded in the two modes $h$ and $\nu$ and, after the gate and retrieval, holds the atom--photon state $(\ket{0_\gamma,+_a}+\ket{1_\gamma,-_a})/\sqrt2$, where $\ket{1_\gamma}$ and $\ket{0_\gamma}$ denote the photon retrieved from mode $h$ or $\nu$. A joint Bell measurement of the two photons at the midpoint heralds entanglement of the two atoms, up to local corrections. Both modes of each photon travel along the same path, so the path phase is common to them and does not affect the heralded state. The communication atoms retain their qubits while the optical memories are free for another attempt.

The success probability is lower than for the single-photon link, because it contains the efficiency of both nodes. Let $p_{\rm loc}$ be the probability per attempt of producing the atom--photon state at one node, including source preparation, writing, retrieval, transport survival and accepted gate outcomes. For ideal two-photon interference, no dark counts and independent nodes, a link of total length $L_0$ succeeds with probability
\begin{equation}
p_{\rm link}=p_{\rm BSM}\left[p_{\rm loc}\eta_{\rm QFC}\eta_d\right]^210^{-\alpha L_0/10},
\label{eq:link}
\end{equation}
where $p_{\rm BSM}$ is the success probability of the optical Bell measurement, $\eta_{\rm QFC}$ the conversion efficiency, $\eta_d$ the detector efficiency and $\alpha$ the fibre attenuation in dB per unit length.

\section{Other operations with the optical interface}
The gate between the condensate and the communication atom enables operations other than the generation of Bell pairs. We describe two of them, namely atom--photon entanglement and state transfer at a single node, and the linking of graph states prepared at distant nodes.

\subsection{Atom--photon entanglement and state transfer}\label{sec:atomphoton}
A single node can also entangle its communication atom with a travelling photon, or transfer the state of an incoming photonic qubit to the atom, as outlined in Sec.~\ref{sec:sequence}. Both operations use the same sequence of storage, gate and retrieval. For a stored qubit $\alpha\ket{0_h}+\beta\ket{1_h}$ and an atom in $\ket{+_a}$, the ideal sequence gives
\begin{equation}
(\alpha\ket{0_h}+\beta\ket{1_h})\ket{+_a}\longrightarrow\alpha\ket{0_\gamma,+_a}+\beta\ket{1_\gamma,-_a},
\label{eq:injection}
\end{equation}
where $\ket{0_\gamma}$ and $\ket{1_\gamma}$ are the two states of the retrieved photonic qubit. For $\alpha=\beta=1/\sqrt2$ this is a maximally entangled state of the atom and the retrieved photon.

To transfer the photonic state to the atom, the retrieved photon is measured in the basis $\ket{\pm_\gamma}=(\ket{0_\gamma}\pm\ket{1_\gamma})/\sqrt2$. The outcome, labelled $m=0$ for $+$ and $m=1$ for $-$, leaves the atom in
\begin{equation}
\ket{\psi_a^{(m)}}=\mathsf H_aZ_a^m\bigl(\alpha\ket{0_a}+\beta\ket{1_a}\bigr),
\label{eq:state_transfer}
\end{equation}
where $\mathsf H_a$ is a Hadamard gate on the atomic qubit. Applying the Hadamard gate and then $Z_a^m$ completes the transfer. Both outcomes are used, so the ideal protocol succeeds with unit probability. If the qubit is encoded in two modes of one photon, the measurement requires interference of the two modes. If it is encoded in the vacuum and one-photon states of mode $h$, it requires a phase reference.

For the second encoding and a photon bandwidth of 100~MHz, the average transfer fidelity is $\overline F_{\gamma\to a}=86.31\%$. This value is not conditioned on a photon detection. It averages over all input states, includes failed writing and reading through the loss channel of Eq.~\eqref{eq:occupationloss}, treats Rydberg loss as a flagged erasure and assumes an ideal measurement. Because it includes photon loss, it is well below the conditional gate fidelity of Table~\ref{tab:results}.

\subsection{Photonic links between remote graph states}\label{sec:graphlink}
The gate can also connect entangled states of many atoms prepared at different nodes. Graph states of the register atoms are generated locally with direct Rydberg gates, and the optical interface provides the connection between them.

Consider a graph state at node $A$ in which one vertex is the communication atom $a$. A gate between $a$ and a memory qubit encoded in the two modes $h$ and $\nu$ and prepared in $(\ket{1_h0_\nu}+\ket{0_h1_\nu})/\sqrt2$ adds the memory as a new vertex connected to $a$, and retrieval converts this vertex into a travelling photon. The photon is then stored at node $B$, where the same gate connects it to the communication atom $b$ of a second graph state, and is retrieved again. At this point the photon is a vertex connected to $a$ and $b$ only. A measurement of the photon in the $Y$ basis leaves $a$ and $b$ connected by an edge, whereas a measurement in the $X$ basis projects them onto an eigenstate of the parity $Z_aZ_b$. In both cases the two graph states are merged into one, up to local corrections that depend on the outcome. The same principle underlies the photon-mediated gate and the nondestructive Bell-state measurement demonstrated between atoms in distant optical cavities~\cite{daiss2021,welte2021}.

The photon is detected only if it is collected after both gates, so the success probability contains the collection probability of both nodes, about $\qph^2\simeq0.46$ for the compensated gate, in addition to the transmission of the channel. A photon lost after the first gate dephases the communication atom $a$. The communication atoms should therefore be connected to the data qubits only after the herald. Because the qubit is encoded in two modes of one photon, this link does not require a stable optical phase between the nodes. Alternatively, the two graph states can be linked with a Bell pair generated as in Sec.~\ref{sec:network} and local gates.

\section{Alternative implementations}\label{sec:discussion}
The results above rely on a specific choice of Rydberg interaction and atomic species. We discuss here two alternatives that relax the main constraints of this choice, namely the density-dependent phase and the need to address the memory and the communication atom independently.

\subsection{F\"orster resonances and lower-density memories}
The density-dependent phase is the main loss of collection in the gate (Sec.~\ref{sec:phasecomp}). Besides compensating it, one can reduce it by lowering the condensate density, provided that the blockade still covers the spin wave. At fixed $N$ and $R_\perp$, a longer condensate would reduce the density shift at the same optical depth [Eq.~\eqref{eq:od}]. The challenge is to maintain blockade over the longer spin wave. One possibility is to tune a Rydberg pair near a F\"orster resonance, as in ensemble single-photon transistors~\cite{tiarks2014forster,gorniaczyk2016}. Near the resonance the pair interaction changes from the van der Waals form, proportional to $s^{-6}$ for a pair separation $s$, to a resonant dipolar form, proportional to $s^{-3}$, which extends the blockade to larger distances. The resonance can be tuned with an electric field.

The $50S_{1/2}+48S_{1/2}\leftrightarrow49P_{1/2}+48P_{1/2}$ resonance demonstrated in $^{87}$Rb~\cite{gorniaczyk2016} illustrates enhanced interactions at lower $n$. In an extended spin wave, the Zeeman-resolved coupling and amplitudes in the pair channels must be propagated through excitation and demotion to account for angular dependence and leakage.

If the enhanced interaction maintains blockade across a longer spin wave, the condensate can be operated at lower density without sacrificing optical depth. The electron--atom scattering contribution to the accumulated phase [Eq.~\eqref{eq:shift}] is then reduced by the lower density, rather than by tuning to the resonance itself.

\subsection{Different species and optical wavelengths}
In our implementation the memory and the communication atom are both $^{87}$Rb and share the state $\ket{5S_{1/2},F=1,m_F=0}$. The optical fields that address the memory therefore also act on the communication atom. A different species for the communication atom, or a different isotope such as $^{85}$Rb, would separate the two sets of transitions in frequency. The communication atom could then remain beside the condensate during storage and readout, as assumed for the rate of stationary atoms in Sec.~\ref{sec:network}. Rubidium--caesium experiments have demonstrated Rydberg blockade, state transfer and a hyperfine controlled-phase gate~\cite{bec_anand2024}. Applying the protocols of Secs.~\ref{sec:singlelink} and \ref{sec:atomphoton} would require compatible traps and sufficient interspecies blockade across the stored mode.

Retrieval from the original ensemble preserves the optical carrier. Transferring the state to a different wavelength would require optical readout of the communication atom or transfer to a second ensemble.

\section{Conclusion and discussion}
We have analysed an optical interface for neutral-atom processors in which an elongated BEC acts as a broadband free-space memory and a mobile communication atom couples the stored excitation to a local register through a Rydberg-blockade gate. For a photon bandwidth of 100~MHz, the centred, uncompensated gate gives heralded entanglement between the communication atoms of two nodes with a conditional fidelity of $97.21\%$ and a heralding probability of about $49\%$ per shared photon.

The optical depth plays a dual role in this architecture. At fixed geometry it improves the write--read efficiency, but it increases the density-dependent Rydberg phase, which accounts for nearly all of the collection lost in the gate. Because this phase is deterministic and stored in the spin wave, it can be compensated with shaped ac Stark pulses. At $t_g=130\ns$ and $z_a=-2\um$, compensation raises the collection probability from $23.7\%$ to $67.5\%$. The conditional Bell fidelity is $99.79\%$. With one stationary atom beside each condensate, the intrinsic Bell-pair generation rate is $1.33\MHz$ on an elementary repeater link.

Three aspects are outside the present model and determine how closely an experiment can approach these values. First, backward retrieval requires the appropriate spin-wave wavevector, set by the control geometry or by additional momentum transfer, and at the chosen waist the Rayleigh length is comparable to the length of the condensate, so diffraction can affect the readout mode. Second, the static estimates of the gas density and of the collisions at the docking site do not replace a calculation of the complete docking trajectory. Third, a rate comparison with cavity-coupled arrays~\cite{hartung,seubert2025} at the same photon bandwidth requires the heralding probability per attempt and the cycle time of each interface, for which Sec.~\ref{sec:opticalcomparison} gives the optical coupling and bandwidth scales.

Beyond distributed quantum computation, the same architecture provides the ingredients of a quantum repeater, namely broadband photonic storage, heralded remote entanglement and local processing of the stored information.

\par\vspace{2pt}
\begin{acknowledgments}
We thank Markus Krutzik for helpful discussions.

E.D. acknowledges financial support from the Max Planck--Harvard Research Center for Quantum Optics postdoctoral scholarship, from the ``laCaixa'' Foundation through the Junior Leader fellowship (ID100010434, code LCF/BQ/PI23/11970036), and from the Rita Levi Montalcini program (Grant No.~PGR21Q3ERW).

M.G. acknowledges support from the Einstein Foundation Berlin (Independent Researcher Grant), from DLR through funds provided by the German Federal Ministry of Research, Technology and Space (BMFTR; OPTIMUS PRIME, grant no. 50SI2655A), and from QuantERA (AL FreSQO), funded by BMFTR (grant no. 16KIS2827) and co-funded by the European Commission. The original concept, scientific objectives, and design of this study were developed by the authors. OpenAI's ChatGPT and Codex were used to assist with mathematical derivations, numerical implementations, and manuscript preparation. The authors independently reviewed and verified the results and take full responsibility for the scientific content of this work.

\end{acknowledgments}
\bibliography{references}
\end{document}